\documentclass[aps,prd,reprint,amsmath,noeprint]{revtex4-2}
\usepackage{orcidlink}
\usepackage{multirow}
\usepackage{slashed}
\allowdisplaybreaks[1]

\renewcommand{\Re}{\operatorname{Re}}
\renewcommand{\Im}{\operatorname{Im}}

\begin{document}
\title{ T-asymmetry due to specific polarizations of muon and vector mesons in the semileptonic decays of
$B^+$ and $D^+\to V\mu^+ \nu$  }

\author{Mao-Zhi Yang,\orcidlink{0000-0002-5052-713X}}\email{ yangmz@nankai.edu.cn}
\author{Yi-Chi Zhang}
\affiliation{School of Physics, Nankai University, Tianjin 300071, P.R. China}
\date{July 30, 2026}

\begin{abstract}
We analyse the time-reverse symmetry violating effects due to the polarizations of the muon and vector mesons in the final state of the semileptonic decays of $B^+$ and $D^+\to V\mu^+ \nu$.  We find that there are possibly $T$-violation effects in the semileptonic decays of the heavy-flavored mesons with vector light mesons in the final state, which stem not only from the muon polarization normal to the decay plane of the semileptonic decay, but also from the the different polarization states of the vector meson. The $T$-violation effect vanishes in the standard model (SM). It can only emerge in some models beyond the  SM, such as the multi-Higgs-doublet model, which depends on the magnitude of the values of parameters in the new physics model.
\end{abstract}

\maketitle

\section{Introduction}

$T$-violation may show up in semileptonic decays of $k_{\mu 3}$ as  the polarization of the muon in the final state perpendicular to the decay plane in the rest frame of the initial meson \cite{Sakurai1958}.  The correlation  related to this $T$-violation effect is $\vec{S}\cdot (\vec{p}_\mu\times\vec{ p}_\pi )$, where $\vec{S}$, $\vec{p}_\mu$ and $\vec{p}_\pi$ are the spin vector of the muon,  the momentum of the muon and pion in the $K^+\to \pi^0 \mu^+\nu$ decay, respectively.  $T$ asymmetry is usually related to $CP$ asymmetry in the theories respecting $CPT$ symmetry.  It has been shown that the contribution of the $T$-odd triple correlation in the standard model (SM)  is zero,  only in some non-standard models the $T$-odd contribution can be non-zero \cite{BG1991,GL1994}. Therefore, if the $T$ asymmetry effect due to the perpendicular polarization of the muon can be found in experiment, it undoubtedly means the existence of interactions of new physics  beyond the SM.

The experimental search for $T$-violating transverse muon  polarization ($P_T$) in the decay of $K_{\mu 3}$ was performed about two decades ago \cite{KEK-E246-2004, KEK-E246-2006}.  No definite signal was found, only upper limit for the transverse muon  polarization  $|P_T|<0.0050$ was set.

In this work, we extend the study of  $T$-violating transverse muon polarization effect in  decays of $K^+\to \pi^0 \mu^+\nu$ to  $B^+$ and $D^+\to V \mu^+\nu$.  We study the $T$-violating effect in $B^+$ and $D^+\to V\mu^+\nu$ decays due to the specific polarizations of the muon and the vector meson in the final state of the semileptonic decay. We find that more $T$-violation terms exist in  $B^+$ and $D^+\to V\mu^+\nu$ decays, and the polarizations of the vector meson can also result in $T$-violation contributions.

The paper is organized as follows.  In Sec. II we present the general analysis of the polarization effects for the muon and the vector meson in the semileptonic decays of the heavy-flavored mesons $B$ and $D$. In Sec. III the $T$-violating contributions are analyzed in the SM and two other non-standard interaction models.  Section IV is for the conclusion and a brief summary.

\section{General analysis of the semileptonic decays of $B^+$ and $D^+\to V \mu^+ \nu$}

For the semileptonic decays of $B^+$ and $D^+\to V \mu^+ \nu$, such as $B^+\to \rho^{0} \mu^+ \nu$ and $D^+\to \bar{K}^{*0} \mu^+ \nu$, the Lorentz invariant amplitude can be generally written as
\begin{equation}
\begin{split}
\mathcal{M}&=F_S \bar{\nu}(p_\nu)\mu (p_\mu, S_\mu)+F_P \bar{\nu}(p_\nu)i\gamma_5\mu (p_\mu, S_\mu)\\
&+ F_V p^\alpha_M\bar{\nu}(p_\nu)\gamma_\alpha\mu (p_\mu, S_\mu)+  F_A p^\alpha_M\bar{\nu}(p_\nu)\gamma_\alpha\gamma_5\mu (p_\mu, S_\mu)\\
&+F^\prime_V \epsilon^\alpha_V\bar{\nu}(p_\nu)\gamma_\alpha\mu (p_\mu, S_\mu)+  F^\prime_A \epsilon^\alpha_V\bar{\nu}(p_\nu)\gamma_\alpha\gamma_5\mu (p_\mu, S_\mu)\\
&+G_V\epsilon_{\alpha\beta\rho\sigma}\epsilon^\beta_V p^\rho_M p^\sigma_V\bar{\nu}(p_\nu)\gamma^\alpha \mu (p_\mu, S_\mu)\\
&+G_A\epsilon_{\alpha\beta\rho\sigma}\epsilon^\beta_V p^\rho_M p^\sigma_V\bar{\nu}(p_\nu)\gamma^\alpha \gamma_5\mu (p_\mu, S_\mu),
\end{split} \label{AM-general}
\end{equation}
where $p_M$ stands for the momentum of the heavy-flavored meson $B$ or $D$, and $p_\mu$, $p_\nu$ the momenta of muon and neutrino, respectively. $S_\mu$ and $\epsilon_V$ are the polarization vectors of the lepton muon and the vector mesons $\rho$ or $K^*$, respectively.

The four-vector for the muon polarization can be written as
\begin{equation}
S_\mu =(S_0, \vec{S})
\end{equation}
with
\begin{equation}
 S_0=\frac{\vec{p}_\mu\cdot \vec{\xi}}{m_\mu},\quad
 \vec{S}=\vec{\xi}+\frac{S_0}{E_\mu+m_\mu}\vec{p}_\mu,
\end{equation}
where $\vec{\xi}$ is the unit vector along the direction of the muon spin in its rest frame, $E\mu$ and $m_\mu$ the muon energy and mass, respectively. The polarization vector selected in this way satisfies $S_\mu\cdot p_\mu =0$ and $S^2_\mu=-1$.

For the polarization of the vector meson, there are two cases:

  (1) The polarization vector of the transverse case
\begin{equation}
\epsilon^T_V=(0, \vec{\zeta}),
\end{equation}
where $\vec{\zeta}$ is the unit vector perpendicular to the 3-momentum of the vector meson $\vec{p}_V$.

  (2) The polarization vector of the longitudinal case
\begin{equation}
\epsilon^L_V=(\frac{|\vec{p}_V|}{m_V}, \frac{E_V|}{m_V}\vec{n}),
\end{equation}
where $m_V$ and $E_V$ are the mass and energy of the vector meson, respectively, and $\vec{n}$ the unit vector along the moving direction of the vector meson.

For both of the two cases of the polarization states, the polarization vectors satisfy the following conditions
\begin{equation}
\epsilon^{T,L}_V\cdot p_V=0, \quad (\epsilon^{T,L}_V)^2=-1.
\end{equation}

The state of the muon polarized in the direction of $\vec{\xi}$ can be obtained by using the projector $\hat{P}=\frac{1}{2}(1+\gamma_5 \slashed{S})$,
\begin{equation}
\mu(p_\mu, S_\mu)= \hat{P}\sum_{i=1}^2 \mu(p_\mu, \lambda_i),
\end{equation}
where $\lambda_i$ $(i=1,2)$ is the index of the muon polarization state in any eigenstates. Note that the projector $\hat{P}$ satisfies the relation $\hat{P}^2=\hat{P}$, and it commutes with
$\slashed{p}_\mu$, $\hat{P}\slashed{p}_\mu=\slashed{p}_\mu \hat{P}$.

The semileptonic decay width of the heavy-flavored particle $B$ or $D$ to a vector meson and muonic lepton pair can be written as
\begin{equation}
\begin{split}
\Gamma =& \int \frac{d^3 p_V}{2 E_V}\frac{d^3 p_\mu}{2 E_\mu}\frac{d^3 p_\nu}{2 E_\nu}(2\pi)^{-5}\delta^4(p_M-p_V-p_\mu-p_\nu)\\
&\times \frac{1}{2E_M}|\mathcal{M}|^2.
\end{split}
\end{equation}

After a few tedious munipulations, $|\mathcal{M}|^2$ can be finally expressed as
\begin{equation}
\begin{split}
&|\mathcal{M}|^2=\Big[1+S_\alpha (P_1+P_2+P_T)^\alpha+\epsilon_{V\alpha}  (K_1+K_2\\ &\quad+K_3+K_T)^\alpha+S_\alpha\epsilon_{V\beta}(K^{\alpha\beta}_T+K^{\alpha\beta})+\epsilon_{V\alpha}\epsilon_{V\beta}\\ 
&\quad\times(J^{\alpha\beta}_T+J^{\alpha\beta})+S_\alpha\epsilon_{V\beta}\epsilon_{V\gamma}(T^{\alpha\beta\gamma}_T+T^{\alpha\beta\gamma})\Big]\phi_0,
\end{split}
\end{equation}
with
\begin{equation}
\begin{split}
\Phi_0&=2p_\mu\cdot p_\nu \big[ |F_S|^2+|F_P|^2+|F^\prime_A|^2+|F^\prime_V|^2\\
 &-m_M^2(|F_A|^2+|F_V|^2)-m_M^2 m_\mu^2(|G_A|^2+|G_V|^2)\big]\\
&+4p_M\cdot p_\mu p_M\cdot p_\nu (|F_A|^2+|F_V|^2)+4m_\mu p_M\cdot p_\nu\\
&\times\big[\Re(F_SF_V^*)-\Im(F_AF_P^*)-m_\mu (\Im(F^\prime_A G_V^*)\\
&+\Im(F^\prime_V G_A^*)   )  \big]
+4(|G_A|^2+|G_V|^2)\big[m_\mu^2\\
&\times(p_M\cdot p_\nu)^2+\frac{1}{2}( (p_M\cdot p_\mu)^2+(p_M\cdot p_\nu)^2  )p_\mu\cdot p_\nu\\
&-p_M\cdot p_\mu p_M\cdot p_\nu p_\mu\cdot p_\nu \big]+4(p_M\cdot p_\mu -p_M\cdot p_\nu)\\
&\times p_\mu\cdot p_\nu [ \Im(F^\prime_A G_V^*)+\Im(F^\prime_V G_A^* )  ],
\end{split}
\end{equation}

\begin{equation}
\begin{split}
P_1^\alpha&=p_M^\alpha \big\{ -4p_\mu\cdot p_\nu [-\Re(F_A^* F_S)+\Im(F_P^*F_V)\\
& +m_\mu(\Im(F^{\prime *}_A G_A)+\Im(F^{\prime *}_V G_V))] \\
&-8m_\mu[ p_M\cdot p_\nu(m_\mu^2 \Re(G^*_A G_V)-\Re(F^*_AF_V))\\
&+\Re(G^*_AG_V)(p_M\cdot p_\nu -p_M\cdot p_\mu) p_\mu\cdot p_\nu] \big\}/\phi_0,
\end{split}
\end{equation}

\begin{equation}
\begin{split}
P_2^\alpha&=p_\nu^\alpha \big\{ 4p_M\cdot p_\mu [\Im(F_P^* F_V)-\Re(F_A^*F_S)]+4m_\mu\\
&\cdot[ p_M\cdot p_\nu(\Im(F^{\prime*}_A G_A)+\Im(F^{\prime*}_V G_V))+\Re(G^*_A G_V)\\
&\cdot(p_M\cdot p_\nu -p_M\cdot p_\mu)(p_M\cdot p_\nu +p_M\cdot p_\mu)\\
&-m_M^2\Re(F^*_AF_V)+\Im(F^*_P F_S)+\Re(F^{\prime*}_A F^\prime_V)\\
&+m_M^2m_\mu^2\Re(G^*_AG_V)]\}/\phi_0,
\end{split}
\end{equation}

\begin{equation}
P_T^\alpha=4\epsilon_{\alpha\beta\rho\gamma}p_M^\beta p_\mu^\rho p_\nu^\gamma [\Re(F_AF_P^*)-\Im(F_SF_V^*)]/\phi_0,
\end{equation}

\begin{equation}
\begin{split}
K_1^\alpha&=4p_M^\alpha \big\{m_\mu^2p_M\cdot p_\nu [\Im(F_V G^*_A)-\Im(F_A^*G_V) ]\\
&+p_\mu\cdot p_\nu(p_M\cdot p_\mu-p_M\cdot p_\nu) [\Im(F_A^* G_V)\\
&-\Im(F_VG_A^*) ]- p_\mu\cdot p_\nu [\Re(F_A F_A^{\prime*})\\
&+\Re(F_V^{\prime*}F_V)] \big\}/\phi_0,
\end{split}
\end{equation}

\begin{equation}
\begin{split}
K_2^\alpha&=4p_\mu^\alpha \big\{ [-m_M^2 p_\mu\cdot p_\nu +p_M\cdot p_\mu p_M\cdot p_\nu \\
&+(p_M\cdot p_\nu)^2][\Im(F_A^* G_V)+\Im(F_V^* G_A)]\quad\quad\\
&+p_M\cdot p_\nu [\Re(F_A F^{\prime*}_A)+\Re(F_V^{\prime*} F_V)] \big\}/\phi_0,
\end{split}
\end{equation}

\begin{equation}
\begin{split}
K_3^\alpha&=4p_\nu^\alpha \big\{ [m_M^2 p_\mu\cdot p_\nu -p_M\cdot p_\mu p_M\cdot p_\nu \\
&-(p_M\cdot p_\mu)^2][\Im(F_A^* G_V)-\Im(F_V G_A^*) ]\\
&+p_M\cdot p_\mu [\Re(F_A F^{\prime*}_A)+\Re(F_V^{\prime*} F_V)]\qquad\quad \\
&+m_\mu[m_M^2m_\mu (\Im(F_A^* G_V)-\Im(F_V G_A^*) )\\
&-\Im(F_P^* F_A^\prime)+\Re(F_V^{\prime*} F_S)]     \big\}/\phi_0,
\end{split}
\end{equation}

\begin{equation}
\begin{split}
K_T^\alpha&=4\epsilon_{\alpha\beta\rho\gamma}p_M^\beta p_\mu^\rho p_\nu^\gamma\big\{ (p_M\cdot p_\mu-p_M\cdot p_\nu)
[\Re(F_A G_A^*)\\
&+\Re(F_V G_V^*)]-[\Im(F_A F^{\prime*}_V)+m_\mu \Im(F_P^* G_A)\\
&-\Im(F_A^{\prime} F_V^*)-m_\mu\Re(F_S G_V^*)]  \big\}/\phi_0,
\end{split}
\end{equation}

\begin{equation}
\begin{split}
K^{\alpha\beta}_T&=\Big\{4\epsilon^\beta_{\;\rho\sigma\delta}p_M^\rho p_\mu^\sigma p_\nu^\delta \big\{ m_\mu
p_M^\alpha [\Re(F_A G_V^*)+\Re(F_V G_A^*)]\\
&+p_\nu^\alpha  [\Im(F_P G_V^*)+\Re(F_S G_A^*)]\big\}\\
&-4\epsilon^{\alpha\beta}_{\;\;\;\;\rho\sigma}p_M^\rho p_\mu^\sigma \big\{m_\mu p_M\cdot p_\nu[\Re(F_AG_V^*)+\Re(F_VG_A^*)]\\
&+p_\mu\cdot p_\nu[\Im(F_PG_V^*)+\Re(F_SG_A^*)]\big\}-4\epsilon^{\alpha\beta}_{\;\;\;\;\rho\sigma}\\
&\times p_M^\rho p_\nu^\sigma \big\{m_\mu [p_M\cdot p_\nu (\Re(F_AG_V^*)+\Re(F_VG_A^*))\\
&+\Im (F_A F^{\prime *}_A) - \Im (F^{\prime }_VF_V^* )]+p_\mu\cdot p_\nu[\Im(F_PG_V^*)\\
&+\Re(F_SG_A^*)]\big\}+4\epsilon^{\alpha\beta}_{\;\;\;\;\rho\sigma}p_\mu^\rho p_\nu^\sigma \big[\Re (F_P F^{\prime *}_A) \\
&+ \Im (F^{\prime }_VF_S^* ) ]\Big\}/\phi_0,
\end{split}
\end{equation}

\begin{equation}
\begin{split}
K^{\alpha\beta}&=\Big\{4g^{\alpha\beta}\big\{ p_\mu\cdot p_\nu [\Im(F_PF^{\prime *}_V)+\Re(F^{\prime *}_AF_S)\\
&-m_M^2m_\mu(\Im(F_A^*G_A)+ \Im(F_V^*G_V))]\\
&+m_\mu [p_M\cdot p_\mu p_M\cdot p_\nu+(p_M\cdot p_\nu)^2] [\Im(F_A^*G_A)\\
&+\Im(F_V^*G_V )]+m_\mu p_M\cdot p_\nu [ \Re(F_AF^{\prime *}_V) \\
&+\Re(F^{\prime *}_AF_V)+m_\mu(\Re(F_P^*G_A)\\
&+\Im(F_S^*G_V))]+(p_M\cdot p_\nu-p_M\cdot p_\mu) p_\mu\cdot p_\nu \\
&\times[\Re(F_P^*G_A)+\Im(F_S^*G_V) ] \big\} -4p_M^\alpha p_\nu^\beta\\
& \times \big\{m_\mu[\Im(F_A^*G_A)+\Im(F_V^* G_V)](p_M\cdot p_\mu \\
&+p_M\cdot p_\nu)+ [\Re(F_P^*G_A)+\Im(F_S^* G_V)]\\
&\times (p_\mu\cdot p_\nu+m_\mu^2)-m_\mu [\Re(F_A F^{\prime*}_V)\\
&+\Re(F^{\prime*}_AF_V)] \big\}+4p_\nu^\alpha p_\nu^\beta \big\{[\Re(F_P^*G_A)\\
&+\Im(F_S^*G_V)]p_M\cdot p_\mu +m_M^2m_\mu [\Im(F_A^*G_A)\\
&+\Im(F_V^*G_V)]  \big\}-4m_\mu p_\nu^\alpha p_M^\beta \big\{[\Im(F_A^*G_A)\\
&+\Im(F_V^*G_V)] p_M\cdot p_\nu+\Re(F_AF^{\prime*}_V)\\
&+\Re(F^{\prime*}_AF_V)\big\}+4m_\mu p_M^\alpha p_M^\beta p_\mu\cdot p_\nu [\Im(F_A^*G_A)\\
&+\Im(F_V^*G_V)]-4p_\nu^\alpha p_\mu^\beta \big\{  [\Re(F_P^* G_A)+\Im(F_S^* G_V)]\\
&\times p_M\cdot p_\nu +\Im(F_P F_V^{\prime *})+\Re(F_A^{\prime *}F_S)\big\}\\
&+4p_M^\alpha p_\mu^\beta p_\mu\cdot p_\nu [\Re(F_P^* G_A)+\Im(F_S^* G_V)]\Big\}/\phi_0,
\end{split}
\end{equation}

\begin{equation}
\begin{split}
J^{\alpha\beta}_T&=4\epsilon^{\alpha}_{\;\rho\sigma\delta}p_M^\rho p_\mu^\sigma p_\nu^\delta (p_\mu^\beta-p_\nu^\beta)[\Re(F^\prime_A G_A^*)\\
&+\Re(F^\prime_V G_V^*)]/\phi_0,
\end{split}
\end{equation}

\begin{equation}
\begin{split}
J^{\alpha\beta}&=\Big\{4p_\mu^\alpha p_\nu^\beta \big\{ (|G_A|^2+|G_V|^2)(m_M^2p_\mu\cdot p_\nu-2p_M\cdot p_\mu\\
&  p_M\cdot p_\nu)+[\Im(F^{\prime *}_AG_V)+\Im (F^{\prime*}_V G_A)](p_M\cdot p_\nu \\
&- p_M\cdot p_\mu)+|F^{\prime *}_A|^2+|F^{\prime*}_V|^2 \big\} \\
&+4p_M^\alpha p_\nu^\beta \big\{(|G_A|^2+|G_V|^2)[ p_M\cdot p_\nu(2m_\mu^2\\
&+p_\mu\cdot p_\nu)-p_M\cdot p_\mu p_\mu\cdot p_\nu]+[\Im(F^{\prime *}_AG_V)\\
&+\Im (F^{\prime*}_V G_A)](p_\mu\cdot p_\nu+m_\mu^2)\big\}\\
&-4p_M^\alpha p_\mu^\beta p_\mu\cdot p_\nu \big\{(|G_A|^2+|G_V|^2)( p_M\cdot p_\nu \\
&-p_M\cdot p_\mu)+\Im(F^{\prime *}_AG_V)+\Im (F^{\prime*}_V G_A)\big\}\\
&-2m_\mu^2p_M^\alpha p_M^\beta  (|G_A|^2+|G_V|^2)p_\mu\cdot p_\nu \\
&+2p_\mu^\alpha p_\mu^\beta  \big\{(|G_A|^2+|G_V|^2)[-m_M^2p_\mu\cdot p_\nu\\
&+2(p_M\cdot p\nu)^2]+2p_M\cdot p_\nu  [\Im(F^{\prime *}_AG_V)\\
&+\Im (F^{\prime*}_V G_A)]\big\}+2p_\nu^\alpha p_\nu^\beta  \big\{(|G_A|^2+|G_V|^2)\\
&\times [-m_M^2(p_\mu\cdot p_\nu+2m_\mu^2)+2(p_M\cdot p\mu)^2]\\
&-2p_M\cdot p_\mu  [\Im(F^{\prime *}_AG_V)+\Im (F^{\prime*}_V G_A)]\big\}\Big\}/\phi_0,
\end{split}
\end{equation}

\begin{equation}
\begin{split}
T^{\alpha\beta\gamma}_T&=4m_\mu\big(g^{\alpha \beta} \epsilon^{\gamma}_{\;\rho\sigma\delta}p_M^\rho p_\mu ^\sigma p_\nu^\delta - \epsilon^{\alpha\beta}_{\;\;\;\;\rho\sigma}p_M^\rho p_\mu ^\sigma p_\nu^\gamma  \\
& - \epsilon^{\alpha\beta}_{\;\;\;\;\rho\sigma}p_M^\rho p_\nu ^\sigma p_\nu^\gamma\big)
[\Re(F^{\prime }_AG_V^*)\\
&+\Re (F^{\prime*}_V G_A)]/\phi_0,
\end{split}
\end{equation}

\begin{equation}
\begin{split}
T^{\alpha\beta\gamma}&=4m_\mu g^{\alpha\beta}p_\nu^\gamma \big\{ [\Im(F^{\prime *}_AG_A)+\Im (F^{\prime*}_V G_V)] p_M\cdot p_\nu \\
&+2\Re(G_A^* G_V)[m_M^2(m_\mu^2+p_\mu\cdot p_\nu)\\
&-p_M\cdot p_\mu p_M\cdot p_\nu-(p_M\cdot p_\mu)^2]\\
&+2\Re(F^{\prime}_AF^{\prime *}_V) \big\}       +4m_\mu g^{\alpha\beta}p_\mu^\gamma \big\{ [\Im(F^{\prime *}_A G_A)\\
&+\Im (F^{\prime*}_V G_V)] p_M\cdot p_\nu +2\Re(G_A^* G_V)\\
&\cdot[-m_M^2 p_\mu\cdot p_\nu+p_M\cdot p_\mu p_M\cdot p_\nu+(p_M\cdot p_\nu)^2] \big\}\\
&-4m_\mu g^{\alpha\beta}p_M^\gamma \big\{ [\Im(F^{\prime *}_A G_A)+\Im (F^{\prime*}_V G_V)]  \\
&\times (p_\mu\cdot p_\nu)+2\Re(G_A^* G_V) [m_\mu^2 p_M\cdot p_\nu \\
&+(p_M\cdot p_\nu-p_M\cdot p_\mu )p_\mu\cdot p_\nu] \big\}- 4m_\mu p_M^\alpha p_\nu^\beta p_\nu^\gamma \\
&\times \big[-2\Re(G^*_A G_V)p_M\cdot p_\mu+ \Im(F^{\prime *}_A G_A)\\
&+\Im (F^{\prime*}_V G_V) \big]
- 4m_\mu p_M^\alpha p_\mu^\beta p_\nu^\gamma \big\{2\Re(G^*_A G_V)\\
&\times (p_M\cdot p_\nu-p_M\cdot p_\mu)+ \Im(F^{\prime *}_A G_A)+\Im (F^{\prime*}_V G_V) \big\}\\
&+ 4m_\mu p_\nu^\alpha p_M^\beta p_\nu^\gamma  \big[2\Re(G^*_A G_V)p_M\cdot p_\nu+ \Im(F^{\prime *}_A G_A)\\
&+\Im (F^{\prime*}_V G_V) \big]+4m_M^2 m_\mu \Re(G^*_AG_V) p_\nu^\alpha(p_\mu^\beta p_\mu^\gamma\\
&-p_\nu^\beta p_\nu^\gamma)+4m_\mu^3 \Re(G^*_AG_V)p_\nu^\alpha p_M^\beta p_M^\gamma \\
&-8m_\mu \Re(G^*_AG_V)p_M^\alpha\big[ p_M^\beta p_\nu^\gamma (p_\mu\cdot p_\nu+m_\mu^2)\\
&+ p_\mu^\beta p_\mu^\gamma p_M\cdot p_\nu\big]    +8m_\mu \Re(G^*_AG_V)\big( p_M^\alpha p_M^\beta p_\mu^\gamma p_\mu\cdot p_\nu\\
&- p_\nu^\alpha p_M^\beta p_\mu^\gamma p_M\cdot p_\mu\big)/\phi_0,
\end{split}
\end{equation}
where $m_M$ and $p_M$ are the mass and momentum of the initial heavy-flavored meson $M^+_Q$ , respectively, and $M^+_Q$ stands for $B^+$ or $D^+$.

The terms $ S_\alpha P_T^\alpha$, $\epsilon_{V\alpha} K_T^\alpha$, $S_\alpha\epsilon_{V\beta} K^{\alpha\beta}_T$, $\epsilon_{V\alpha}\epsilon_{V\beta} J^{\alpha\beta}_T$, and $S_\alpha\epsilon_{V\beta}\epsilon_{V\gamma} T^{\alpha\beta\gamma}_T$ are odd under time-reversal transformation, since they are proportional to  $\vec{p}_\mu\times \vec{p}_\nu\cdot \vec{S}$, $\vec{p}_\mu\times \vec{p}_\nu\cdot \vec{\epsilon}_V$, $\vec{S}\times \vec{\epsilon}_V\cdot\vec{p}_\mu$, $\vec{S}\times \vec{\epsilon}_V\cdot\vec{p}_\nu$ in the rest frame of the initial heavy meson $B^+$ or $D^+$, which means that $T$-odd contributions come from the cases where either the polarizations of the muon and the vector meson transverse to the decay plane of the decay process,  and the plane constructed by $\vec{S}$ and $\vec{\epsilon}_V$ unparallel to the decay plane. These $T$-odd terms in the rest frame of the initial meson can be written in three-dimensional form

\begin{equation}
 P_T^\alpha S_\alpha=4m_{M}\vec{p}_\mu\times \vec{p}_\nu\cdot \vec{S}f_{p_T}/\phi_0,
\end{equation}

\begin{equation}
 K_T^\alpha \epsilon_{V\alpha}=4m_{M}\vec{p}_\mu\times \vec{p}_\nu\cdot \vec{\epsilon} _Vf_{K_T}/\phi_0,
\end{equation}

\begin{equation}
\begin{split}
& K^{\alpha\beta}S_\alpha\epsilon_{V\beta}=-4m_{M}\big(\vec{p}_\mu\times \vec{p}_\nu\cdot \vec{\epsilon}_V f_{K_T}^a\\
&\;\;\;+\vec{S}\times \vec{\epsilon}_V\cdot\vec{p}_\mu  f_{p_T}^b+\vec{S}\times \vec{\epsilon}_V\cdot\vec{p}_\nu  f_{p_T}^c \big)/\phi_0\\
& \;\;\; -4\big(E_\nu \vec{S}\times \vec{\epsilon}_V\cdot\vec{p}_\mu
        -E_\mu \vec{S}\times \vec{\epsilon}_V\cdot\vec{p}_\nu \\
&\;\;\;-S^0 \vec{p}_\mu\times \vec{p}_\nu\cdot \vec{\epsilon}_V
       +\epsilon^0_V\vec{p}_\mu\times \vec{p}_\nu\cdot \vec{S}\big)  f_{p_T}^d/\phi_0,
\end{split}
\end{equation}
\begin{equation}
\begin{split}
 J^{\alpha\beta}_T\epsilon_{V\alpha}\epsilon_{V\beta}=&-4m_M \vec{p}_\mu\times \vec{p}_\nu\cdot \vec{\epsilon}_V \\
& \times (p_\mu\cdot\epsilon_V -p_\nu\cdot\epsilon_V) f_{J_T}/\phi_0,
\end{split}\label{evev}
\end{equation}

\begin{equation}
\begin{split}
 &T^{\alpha\beta\gamma}_T S_\alpha\epsilon_{V\beta}\epsilon_{V\gamma}=-4m_M m_\mu\big( \vec{S}\cdot \vec{\epsilon}_V \vec{p}_\mu\times \vec{p}_\nu\cdot \vec{\epsilon}_V\\
&\quad\quad\quad+p_\nu \cdot \epsilon_V \vec{S}\times \vec{\epsilon}_V\cdot\vec{p}_\mu+p_\nu \cdot \epsilon_V \vec{S}\times \vec{\epsilon}_V\cdot\vec{p}_\nu )\\
& \quad\quad\quad \cdot f_{T_T}/\phi_0,
\end{split}
\end{equation}
with
\begin{equation} \label{coefficcient-1}
f_{p_T}=\Re(F_AF_P^*)-\Im(F_SF_V^*),
\end{equation}
\begin{equation}
\begin{split}
 f_{K_T}=&m_M (E_\mu-E_\nu)[\Re(F_A G_A^*)+\Re(F_V G_V^*)]\\
&-[\Im(F_A F^{\prime*}_V)+m_\mu \Im(F_P^* G_A)\\
&-\Im(F_A^{\prime} F_V^*)-m_\mu\Re(F_S G_V^*)],
\end{split}
\end{equation}

\begin{equation}
\begin{split}
f_{K_T}^a= &m_\mu p_M\cdot S [\Re(F_A G_V^*)+\Re(F_V G_A^*)]\\
&+p_\nu\cdot S [\Im(F_P G_V^*)+\Re(F_S G_A^*)],
\end{split}
\end{equation}
\begin{equation}
\begin{split}
f_{K_T}^b= & m_\mu p_M\cdot p_\nu[\Re(F_AG_V^*)+\Re(F_VG_A^*)]\\
&+p_\mu\cdot p_\nu[\Im(F_PG_V^*)+\Re(F_SG_A^*)],
\end{split}
\end{equation}
\begin{equation}
\begin{split}
f_{K_T}^c= & m_\mu [p_M\cdot p_\nu (\Re(F_AG_V^*)+\Re(F_VG_A^*))\\
&+\Im (F_A F^{\prime *}_A) - \Im (F^{\prime }_VF_V^* )]\\
&+p_\mu\cdot p_\nu[\Im(F_PG_V^*)+\Re(F_SG_A^*)],
\end{split}
\end{equation}

\begin{equation}
f_{K_T}^d=\Re (F_P F^{\prime *}_A) + \Im (F^{\prime }_VF_S^* ),
\end{equation}

\begin{equation}
f_{J_T}=\Re(F^\prime_A G_A^*)+\Re(F^\prime_V G_V^*),
\end{equation}

\begin{equation}\label{coefficcient-n}
f_{T_T}=\Re(F^{\prime }_AG_V^*)+\Re (F^{\prime*}_V G_A)
\end{equation}
Note that, (1)  Eq. (\ref{evev}) is always zero for either the vector meson is transversely or longitudinally polarized, which can be easily seen in the rest frame of the initial decaying particle; (2) The form factors $F_{S,P,V,A}$ are in general proportional to $\epsilon_V\cdot q$, where $q=p_M-p_V$.  If the vector meson is transversely polarized, $\epsilon_V\cdot q=0$, which can be seen in the rest frame of the initial decaying particle. Therefore,  for the transverse polarization of the vector meson, the form factors
\begin{equation}
F_{S,P,V,A}=0.
\end{equation}
Then
\begin{equation}\label{F-zero}
f_{p_T}=0,\; f_{K_T}=0, \; f_{K_T}^{a,b,c,d}=0
\end{equation}
for the vector meson is transversely polarized.

Several cases for the polarizations of the muon and vector meson are given in the following:

\vspace{0.5cm}
\noindent 1) Both the muon and the vector meson are transversely polarized relevant to the decay plane of the initial decaying particle $B$ or $D$. Then $\vec{S}$ and $\vec{\epsilon}_V$ are either parallel or anti-parallel. The polarization results are

\begin{equation}\label{PT-Z}
 P_T^\alpha S_\alpha=4m_{M}\vec{p}_\mu\times \vec{p}_\nu\cdot \vec{S}f_{p_T}/\phi_0=0,
\end{equation}
\begin{equation}\label{KT-Z}
 K_T^\alpha \epsilon_{V\alpha}=4m_{M}\vec{p}_\mu\times \vec{p}_\nu\cdot \vec{\epsilon} _Vf_{K_T}/\phi_0=0,
\end{equation}
\begin{equation}\label{KJ-Z}
 K^{\alpha\beta}S_\alpha\epsilon_{V\beta}=0,\;\;\; J^{\alpha\beta}_T\epsilon_{V\alpha}\epsilon_{V\beta}=0,
\end{equation}
\begin{equation}\label{triple-SVV}
\begin{split}
T^{\alpha\beta\gamma}_T S_\alpha\epsilon_{V\beta}\epsilon_{V\gamma}=&-4m_M m_\mu\big( \pm \vec{p}_\mu\times \vec{p}_\nu\cdot \vec{\epsilon}_V)\\
 &\cdot  f_{T_T}/\phi_0,
\end{split}
\end{equation}
where the results of Eqs. (\ref{PT-Z}), (\ref{KT-Z}) and the first equation of (\ref{KJ-Z}) are becauses of the null result of the factors in Eq. (\ref{F-zero}) for transverse polarization of the vector meson. The signs ``$+$" and ``$-$" of  $\pm$ in Eq. (\ref{triple-SVV}) are relevant to the cases that $\vec{S}$ and $\vec{\epsilon}_V$ are parallel and anti-parallel, respectively.

\vspace{0.5cm}
\noindent 2) The polarization of muon is perpendicular to the decay plane of the decaying particle, while the polarization of  the vector meson is in the decay plane, for which  $\vec{\epsilon}_V$ can still be either perpendicular or parallel to the momentum of the particle $V$. The results are

\begin{equation}
 P_T^\alpha S_\alpha=4m_{M}\vec{p}_\mu\times \vec{p}_\nu\cdot \vec{S}f_{p_T}/\phi_0,
\end{equation}
\begin{equation}
 K_T^\alpha \epsilon_{V\alpha}=0,
\end{equation}
\begin{equation}
\begin{split}
& K^{\alpha\beta}S_\alpha\epsilon_{V\beta}=-4m_{M}\big(\vec{S}\times \vec{\epsilon}_V\cdot\vec{p}_\mu  f_{p_T}^b\\
&\;\;\;+\vec{S}\times \vec{\epsilon}_V\cdot\vec{p}_\nu  f_{p_T}^c \big)/\phi_0-4\big(E_\nu \vec{S}\times \vec{\epsilon}_V\cdot\vec{p}_\mu\\
& \;\;\;         -E_\mu \vec{S}\times \vec{\epsilon}_V\cdot\vec{p}_\nu  +\epsilon^0_V\vec{p}_\mu\times \vec{p}_\nu\cdot \vec{S}\big)  f_{p_T}^d/\phi_0,
\end{split}
\end{equation}
\begin{equation}
\begin{split}
 J^{\alpha\beta}_T\epsilon_{V\alpha}\epsilon_{V\beta}=0,
\end{split}\label{evev2}
\end{equation}
\begin{equation}
\begin{split}
 T^{\alpha\beta\gamma}_T S_\alpha\epsilon_{V\beta}\epsilon_{V\gamma}=&-4m_M m_\mu(p_\nu \cdot \epsilon_V)\vec{S}\times \vec{\epsilon}_V\cdot \vec{q} \\
&\quad\quad \cdot f_{T_T}/\phi_0.
\end{split}
\end{equation}

\vspace{0.5cm}
\noindent 3) The polarization of muon is within the decay plane of the initial decaying particle, while the polarization of  the vector meson is normal to the decay plane. The results are
\begin{equation}
 P_T^\alpha S_\alpha=0,\quad K_T^\alpha \epsilon_{V\alpha}=0,
\end{equation}
\begin{equation}
 K^{\alpha\beta}S_\alpha\epsilon_{V\beta}=0,\quad J^{\alpha\beta}_T\epsilon_{V\alpha}\epsilon_{V\beta}=0,
\end{equation}
\begin{equation}
T^{\alpha\beta\gamma}_T S_\alpha\epsilon_{V\beta}\epsilon_{V\gamma}=0,
\end{equation}
where Eq. (\ref{F-zero}) and $p_\nu \cdot \epsilon_V=0$ are used for the polarization of the vector meson being normal to the decay plane. So in this case no $T$-violation effect can be found.

\section{The $T$-asymmetry terms in several interaction models}

In this section we give the analysis of $T$-asymmetry contributions in the SM and two interaction models beyond the SM.

\subsection{The standard model}
In the standard model, the effective Hamiltonian for the semileptonic decays of $B^+$ and $D^+$ mesons is
\begin{equation}
\mathcal{H}_{eff}=\frac{G_F}{\sqrt{2}} V_{qq^\prime}^* \bar{\nu}\gamma_\alpha (1-\gamma_5)\mu \;\bar{q^\prime} \gamma^\alpha (1-\gamma_5)q+h.c.,
\end{equation}
where $G_F$ is the Fermi constant, $ V_{qq^\prime}$ the Cabibbo-Kobayashi-Maskawa (CKM) matrix element, $q$ the up-type quarks, and $q^\prime$ the down-type quarks. The decay amplitude of $B^+$ and $D^+\to V \mu^+ \nu$ can be written as
\begin{equation}
\mathcal{M}=\frac{G_F}{\sqrt{2}} V_{qq^\prime}^* \bar{\nu}\gamma_\alpha (1-\gamma_5)\mu <V|\bar{q^\prime} \gamma^\alpha (1-\gamma_5)q|M^+_Q>, \label{amplitude1}
\end{equation}
where $M^+_Q$ stands for the heavy-flavored meson $B^+$ or $D^+$ with one heavy quark $Q$ (or  $\bar{Q}$) in it. For $B^+$ decay, $q=u$, $q^\prime =b$, while for $D^+$ decay, $q=c$, $q^\prime =d$ or $s$. The hadronic matrix element can be decomposed according to its Lorentz structure

\begin{equation}
\begin{split}
& <V|\bar{q^\prime} \gamma^\alpha (1-\gamma_5)q|M^+_Q>\\
&\;\;\;\;\;=\frac{2}{m_M+m_V} \epsilon^\alpha_{\;\;\beta\rho\sigma}\epsilon_V^\beta p_M^\rho p_V^\sigma V(q^2)\\
 &\;\;\;\;+ i\big\{ \big(\epsilon_V^\alpha-\frac{\epsilon_V\cdot q}{q^2}q^\alpha\big)(m_M+m_V)A_1(q^2)\\
&\;\;\;\;-\epsilon_V\cdot q\big(\frac{p_M^\alpha+p_V^\alpha}{m_M+m_V}-\frac{m_M-m_V}{q^2}q^\alpha\big)A_2(q^2)\big\}
\\
 &\;\;\;\; +i\frac{\epsilon_V\cdot q}{q^2} 2m_V q^\alpha A_0(q^2),
 \end{split} \label{FM_BtoV}
\end{equation}
where $q=p_M-p_V=p_\mu+p_\nu$, and $V$,  $A_0$, $A_1$ and $A_2$ are the form factors for $M_Q^+\to V$ transition.  A relation is held for the form factors $A_0$, $A_1$ and $A_2$ to ensure that Eq. (\ref{FM_BtoV}) does not contain singularity as $q^2\to 0$,
\begin{equation}
A_0(0)=\frac{m_M+m_V}{2m_V} A_1(0)-\frac{m_M-m_V}{2m_V} A_2(0).
\end{equation}

Subsituting Eq. (\ref{FM_BtoV}) into Eq. (\ref{amplitude1}), and using the Dirac equation for the anti-muon and the neutrino, one can obtain the form factors defined in Eq. (\ref{AM-general}) in the standard model, which are
\begin{equation}
\begin{split}
F^0_S=&i F^0_P=-i\frac{G_F}{\sqrt{2}} V_{qq^\prime}^*\epsilon_V\cdot q m_\mu\Big\{\frac{A_2(q^2)}{m_M+m_V} \\
&+\frac{1}{q^2}\big[2m_V A_0(q^2)-(m_M+m_V)A_1(q^2)\\
&+(m_M-m_V)A_2(q^2)\big]\Big\},
\end{split}\label{FM-SMa}
\end{equation}

\begin{equation}\label{FM-SMb}
F^0_V=-F^0_A=i\frac{G_F}{\sqrt{2}} V_{qq^\prime}^*\frac{2\epsilon_V\cdot q }{m_M+m_V}A_2(q^2),
\end{equation}

\begin{equation}\label{FM-SMc}
F^{\prime 0}_V=-F^{\prime 0}_A=i\frac{G_F}{\sqrt{2}} V_{qq^\prime}^*(m_M+m_V)A_1(q^2),
\end{equation}

\begin{equation}\label{FM-SMd}
G^0_V=-G^0_A=\frac{G_F}{\sqrt{2}} V_{qq^\prime}^*\frac{2V(q^2) }{m_M+m_V}.
\end{equation}
With the above form factors, we can obtain the factors $f_{p_T}$, $f_{K_T}$, $\cdots$, etc. in Eqs. (\ref{coefficcient-1}) to (\ref{coefficcient-n}) that are relevant to the time-asymmetric contributions in the semileptonic decays of $B^+$ and $D^+\to V \mu^+\nu$. We have
\begin{equation}\label{SM-FT}
f_{p_T}=0,\; f_{K_T}=0, \; f_{K_T}^{a,b,c,d}=0, \; f_{J_T}=0, f_{T_T}=0
\end{equation}
and

\vspace{1cm}
\begin{widetext}
\begin{equation}
\begin{split}
\phi_0=&\frac{G_F^2 |V_{qq^\prime}|^2}{2}\Big\{\frac{8\big[4E_\nu^2m_M^2m_\mu^2+(E_\mu-E_\nu)^2m_M^2(q^2-m_\mu^2)\big] V(q^2)^2}{(m_M+m_V)^2}+\frac{32E_\mu E_\nu m_M^2(\epsilon_V\cdot q)^2}{(m_M+m_V)^2}A_2(q^2)^2\\
&+16E_\nu m_M m_\mu ^2\Big\{  V(q^2) A_1(q^2)+\frac{(\epsilon_V\cdot q)^2 A_2(q^2)}{m_M+m_V}\Big(\frac{ A_2(q^2)}{m_M+m_V}
+\frac{1}{q^2}\big[(m_M-m_V) A_2(q^2)+2m_V A_0(q^2)\\
&-(m_M+m_V) A_1(q^2) \big]\Big) \Big\}+2(q^2-m_\mu^2)\Big\{(m_M+m_V)^2 A_1(q^2)^2- \frac{4m_M^2 [m_\mu^2 V(q^2)^2+(\epsilon_V\cdot q)^2A_2(q^2)^2] }{(m_M+m_V)^2}\\
&+\Big(\frac{ A_2(q^2)}{m_M+m_V}+\frac{1}{q^2}\big[(m_M-m_V) A_2(q^2)+2m_V A_0(q^2)-(m_M+m_V) A_1(q^2) \big]\Big)^2
(\epsilon_V\cdot q)^2  m_\mu^2\Big\}\Big\}.
\end{split}\label{phi0-SM}
\end{equation}
\end{widetext}

Therefore, from Eq. (\ref{SM-FT}), we can see that there is no $T$-asymmetry in the semileptonic decays of $B^+$ and $D^+\to V \mu^+\nu$ within the standard model.

\subsection{The left-right symmetric model}

In the left-right symmetric model, both $V-A$ and $V+A$ currents are involved in the weak interactions \cite{PS1974,MP1975a,MP1975b,SM1975}. The decay amplitude of $B^+$ and $D^+\to V \mu^+\nu$ in the models with $V-A$ and $V+A$ interactions can be generally written as \cite{BG1991}
\begin{equation}
\begin{split}
\mathcal{M}=&\frac{G_F}{\sqrt{2}} V_{qq^\prime}^*<V|X\bar{q^\prime} \gamma^\alpha (1-\gamma_5)q \bar{\nu}\gamma_\alpha (1-\gamma_5)\mu \\
&+Y\bar{q^\prime} \gamma^\alpha (1-\gamma_5)q \bar{\nu}\gamma_\alpha (1+\gamma_5)\mu \\
&+ Z\bar{q^\prime} \gamma^\alpha (1+\gamma_5)q \bar{\nu}\gamma_\alpha (1-\gamma_5)\mu \\
&+W\bar{q^\prime} \gamma^\alpha (1+\gamma_5)q \bar{\nu}\gamma_\alpha (1+\gamma_5)\mu|M^+_Q>,
\end{split}\label{MLR}
\end{equation}
where $X$, $Y$, $W$, and $Z$ are complex factors arising from the $V-A$ and $V+A$ interactions. The hadronic matrix elements of the vector and axial vector currents are
\begin{equation}
 <V|\bar{q^\prime} \gamma^\alpha q|M^+_Q>= \frac{2}{m_M+m_V} \epsilon^\alpha_{\;\;\beta\rho\sigma}\epsilon_V^\beta p_M^\rho p_V^\sigma V(q^2)
  \label{FMV}
\end{equation}
and
\begin{equation}
\begin{split}
& <V|\bar{q^\prime} \gamma^\alpha \gamma_5q|M^+_Q>\\
&\;\;\;\;\;=- i\big\{ \big(\epsilon_V^\alpha-\frac{\epsilon_V\cdot q}{q^2}q^\alpha\big)(m_M+m_V)A_1(q^2)\\
&\;\;\;\;-\epsilon_V\cdot q\big(\frac{p_M^\alpha+p_V^\alpha}{m_M+m_V}-\frac{m_M-m_V}{q^2}q^\alpha\big)A_2(q^2)\big\}
\\
 &\;\;\;\; -i\frac{\epsilon_V\cdot q}{q^2} 2m_V q^\alpha A_0(q^2).
 \end{split} \label{FMA}
\end{equation}
Substituting the hadronic matrix elements of the vector and axial vector currents in Eqs (\ref{FMV}) and (\ref{FMA}) into Eq. (\ref{MLR}) and comparing it with Eq. (\ref{AM-general}), we can obtain the form factors in the left-right symmetric model as
\begin{equation}
\begin{split}
&F_S=-i m\mu (W-X-Y+Z) \phi_{SP}, \\
&F_P=m_\mu (W+X-Y-Z)\phi_{SP},
\end{split}
\end{equation}
where
\begin{equation}
\begin{split}
&\qquad\phi_{SP}=\frac{\epsilon_V\cdot q}{q^2} \Big[-2A_0(q^2) m_V (m_M+m_V)\\
&\qquad\qquad+A_1(q^2) (m_M+m_V)^2-A_2(q^2)(m_M^2\\
&\qquad\qquad-m_V^2+q^2)\Big]/(m_M+m_V)
\end{split}
\end{equation}
and
\begin{equation}
\begin{split}
&F_V=2i (W-X-Y+Z)\frac{\epsilon_V\cdot q A_2(q^2)}{m_M+m_V},\\
&F_A=2i (W+X-Y+Z)\frac{\epsilon_V\cdot q A_2(q^2)}{m_M+m_V},
\end{split}
\end{equation}

\begin{equation}
\begin{split}
&F^\prime_V=-i (W-X-Y+Z) A_1(q^2)(m_M+m_V),\\
&F^\prime_A=-i (W+X-Y-Z) A_1(q^2)(m_M+m_V),
\end{split}
\end{equation}
\begin{equation}
\begin{split}
&G_V=2 (W+X+Y+Z) V(q^2)/(m_M+m_V),\\
&G_A=2 (W-X+Y-Z) V(q^2)/(m_M+m_V).
\end{split}
\end{equation}
With the above form factors and using Eqs. ( \ref{coefficcient-1}) $\sim$  ( \ref{coefficcient-n}) ,  we can obtain the factors relevant to T-violation in the left-right symmetric model as
\begin{equation}
f_{p_T}=0,\; f_{K_T}=0, \; f_{K_T}^{a,b,c,d}=0, \; f_{J_T}=0, f_{T_T}=0.
\end{equation}
Therefore, there is no T-violating contributions due to the polarizations of the muon and vector meson in the semileptonic decays of the heavy-flavored $B$ and $D$ mesons with the interactions of $V-A$ and $V+A$ currents in the left-right symmetric model.

\subsection{The multi-Higgs-doublet model}

Semileptonic decays of mesons can be induced by the charged Higgs boson through its Yukawa interactions with quarks and leptons. The charged Higgs bosons exist in the theoretical models with more than one Higgs-doublet  \cite{Wei1976,GW1977,BBG1985}. The Yukawa interaction of quarks and leptons with the charged Higgs can be written as \cite{BG1991}
\begin{equation}
\begin{split}
\mathcal{L}_Y&=\Big(\frac{G_F}{\sqrt{2}}\Big)^{1/2}\sum_{k=1}^2\Big[\alpha_k m_{dj} V_{ij}\bar{u}_i (1+\gamma_5)d_j\\
   &+\beta_k m_{ui} V_{ij}\bar{u}_i (1-\gamma_5)d_j+\gamma_k m_{li} \bar{\nu}_i (1+\gamma_5)l_j\Big]\\
   &\cdot H^+_k+h.c.,
\end{split}
\end{equation}
where $i, j=1,2,3$ are the family numbers for lepton and quarks. $m_{dj}$, $m_{ui}$ and $m_{li}$ are the masses of the down-type, up-type quarks, and charged leptons, respectively. The factors $\alpha_k$, $\beta_k$ and $\gamma_k$ are complex coupling constants, which satisfy the following relations \cite{Cheng1982,Cheng1983,Cheng1986}
\begin{equation}
\frac{\Im(\alpha_2\beta_2^*)}{ \Im(\alpha_1\beta_1^*)}=\frac{\Im(\beta_2\gamma_2^*)}{ \Im(\beta_1\gamma_1^*)}=\frac{\Im(\alpha_2\gamma_2^*)}{ \Im(\alpha_1\gamma_1^*)}=-1
\end{equation}
and
\begin{equation}
\frac{1}{v^2_2}\Im(\alpha_1\gamma^*_1)=-\frac{1}{v^2_1}\Im(\beta_1\gamma^*_1)=-\frac{1}{v^2_3}\Im(\alpha_1\beta^*_1),
\end{equation}
where $v_i\; (i=1,2,3)$ are the vacuum expectation values (VEV's) of the Higgs doublets and $v=(v_1^2+v_2^2+v_3^2)^{1/2}=(2\sqrt{2}G_F)^{-1/2}$.

The decay amplitudes of $B^+$ and $D^+\to V\mu^+\nu$ can be written as
\begin{equation}
\mathcal{M}=\mathcal{M}^0+\mathcal{M}^1,
\end{equation}
where $M^0$ is the decay amplitue in the SM, which is given in Eq. (\ref{amplitude1}), and $M^1$ the part contributed by the charged Higgs boson, which is
\begin{equation}
\begin{split}
M^1=&-\frac{G_F}{\sqrt{2}}V^*_{qq^\prime}m_\mu\sum_{k=1}^2<V|\frac{\alpha^*_k\gamma_k}{m^2_{H_k}}m_{q^\prime}\bar{q}^\prime (1-\gamma_5)q\bar{\nu}(1+\gamma_5)\mu \\
&+\frac{\beta^*_k\gamma_k}{m^2_{H_k}}m_{q}\bar{q}^\prime (1+\gamma_5)q\bar{\nu}(1+\gamma_5)\mu |M^+_Q>.
\end{split}
\end{equation}
As in Ref. \cite{BG1991}, we assume that $m_{H_2}>>m_{H_1}$ and denote $m_{H_2}=m_H$. Using the matrix elements
\begin{equation}
\begin{split}
<V|\bar{q}^\prime q|M^+_Q>&=\frac{q_\alpha}{m_q-m_{q^\prime}}<V|\bar{q}^\prime \gamma^\alpha q|M^+_Q>,\\
<V|\bar{q}^\prime \gamma_5 q|M^+_Q>&=\frac{-q_\alpha}{m_q+m_{q^\prime}}<V|\bar{q}^\prime \gamma^\alpha\gamma_5 q|M^+_Q>,
\end{split}
\end{equation}
we obtain that
\begin{equation}\label{FM-MHS-a}
\begin{split}
&F_S=F_S^0+F_S^1,\; F_P=F_P^0+F_P^1,\; \\
& F_V=F_V^0,\;   F_A=F_A^0,\\
& F_V^\prime=F_V^{0\prime},\;  F_A^\prime=F_A^{0\prime},\\
& G_V=G_V^0,\;   G_A=G_A^0,
\end{split}
\end{equation}
where $F_{S,P,V,A}^{0(\prime)}$ and $G_{V,A}^0$ are the form factors in the SM, which are given in Eqs. (\ref{FM-SMa})$\sim$ (\ref{FM-SMd}), and
\begin{equation}\label{FM-MHS-b}
\begin{split}
F_{S}^1=&i F_P^1=i\frac{\epsilon_V\cdot q}{m_H^2 (m_{q^\prime}+m_q)}\sqrt{2}G_F V^*_{qq^\prime} m_Vm_\mu \\
&\times A_0(q^2)\gamma_1\big(\alpha_1^*m_{q^\prime}-\beta_1^* m_q\big).
\end{split}
\end{equation}

With the form factors given in Eqs. (\ref{FM-MHS-a}) and  (\ref{FM-MHS-b}), the factors relevant to the $T$-violation contributions are
\begin{equation} \label{Multi-H-F1}
\begin{split}
f_{p_T}&= \frac{4G_F^2 |V_{qq^\prime}|^2}{(m_{q^\prime}+m_q)(m_H+m_V)m_H^2}(\epsilon_V\cdot q)^2 m_V m_\mu \\
 & \times A_0(q^2)A_2(q^2) \Im (\alpha_1\beta^*_1) \Big(\frac{v_2^2}{v_3^2}m_{q^\prime}+\frac{v_1^2}{v_3^2}m_{q}\Big),
\end{split}
\end{equation}   
\begin{equation}
\begin{split}
f_{K_T}=&-\frac{4 G_F^2 |V_{qq^\prime}|^2 m_\mu^2}{(m_{q^\prime}+m_q)(m_H+m_V)m_H^2}(\epsilon_V\cdot q) m_V  \\
 & \times A_0(q^2)V(q^2) \Im (\alpha_1\beta^*_1) \Big(\frac{v_2^2}{v_3^2}m_{q^\prime}+\frac{v_1^2}{v_3^2}m_{q}\Big),
\end{split}
\end{equation} 
\begin{equation}
\begin{split}
f_{K_T}^a=& \frac{4G_F^2 |V_{qq^\prime}|^2p_\nu\cdot S}{(m_{q^\prime}+m_q)(m_H+m_V)m_H^2}(\epsilon_V\cdot q) m_V  m_\mu \\
 & \times A_0(q^2)V(q^2) \Im (\alpha_1\beta^*_1) \Big(\frac{v_2^2}{v_3^2}m_{q^\prime}+\frac{v_1^2}{v_3^2}m_{q}\Big),
\end{split}
\end{equation} 
\begin{equation}
\begin{split}
f_{K_T}^b=&f_{K_T}^c=\\
& \frac{4G_F^2 |V_{qq^\prime}|^2p_\mu\cdot p_\nu}{(m_{q^\prime}+m_q)(m_H+m_V)m_H^2}(\epsilon_V\cdot q) m_V  m_\mu \\
 & \times A_0(q^2)V(q^2)\Im (\alpha_1\beta^*_1) \Big(\frac{v_2^2}{v_3^2}m_{q^\prime}+\frac{v_1^2}{v_3^2}m_{q}\Big) ,
\end{split}
\end{equation} 
\begin{equation} \label{Multi-H-F6}
\begin{split}
f_{K_T}^d=& -\frac{2G_F^2 |V_{qq^\prime}|^2}{(m_{q^\prime}+m_q)m_H^2}(\epsilon_V\cdot q) m_V  m_\mu (m_H+m_V) \\
 & \times A_0(q^2)A_1(q^2) \Im \big(\alpha_1^*\gamma_1 m_{q^\prime}-\beta_1^* \gamma_1 m_q\big)\,
\end{split}
\end{equation} 
and
\begin{equation}
f_{J_T}=0,\; f_T=0.
\end{equation}

From Eqs.  (\ref{Multi-H-F1}) $\sim$  (\ref{Multi-H-F6}), we can see that all the factors $f_{p_T}$, $f_{K_T}$, and $f_{K_T}^{a,b,c,d}$ depend on $\epsilon_V\cdot q$. Therefore, to get non-zero $T$-asymmetry contributions,  the vector meson must be longitudinally polarized which is within the decay plane of the initial particle in the rest frame, for which
\begin{equation}
\epsilon_V=\epsilon_V^L,
\end{equation}
and
\begin{equation}
\begin{split}
\epsilon_V\cdot q&=\epsilon_V\cdot (p_M-p_V)=\epsilon_V\cdot p_M=\epsilon_V^L\cdot p_M\\
  &=\frac{m_M}{m_V}|\vec{p}_V|.
\end{split}
\end{equation}

So the promising way to detect the $T$-asymmetry effect is measuring the muon in transverse polarization, and the vector meson in longitudinal polarization according to the multi-Higgs-doublet model.

\section{The conclusion and summary}

We analyze the $T$-violation effects due to the polarizations of the muon and the vector meson in the semileptonic decays of $B^+$ and $D^+\to V \mu^+\nu$. There are possibly $T$-violating contributions as the muon being transversely polarized relevant to the decay plane in the rest frame of the initial particle, and the vector meson either transversely or longitudinally polarized. We also give the analysis of the $T$-violation in both the SM and two interaction models beyond the SM. We find that there is no $T$-violation effect due to the specific polarizations of the muon and the vector meson in the SM, while $T$-violation due to the transverse polarization of the muon can exist in the multi-Higgs-doublet model. The promising way to detect the $T$-violation effect is measuring the muon in transverse polarization, and the vector meson being longitudinally polarized.

Measuring $T$-asymmetry effect due to the polarizations of the muon and the vector meson in the semileptonic decays of the heavy-flavored mesons can help to detect the existence of the new physics beyond the SM and constrain the parameter space of the new physics model.

\vspace{0.5cm}
\acknowledgments
One of the authors (M.Z. Yang) thanks Hai-Bo Li for useful discussions. This work is supported in part by the National Natural Science Foundation of China under
Contracts No.12275139, 12535006.


\end{document}